# From panorama to portrait: sweep-coarse sensing steers comb-refined precision in fast and ambiguity-free frequency measurement

Hang Yang[a,b], Taixia Shi[a,b], Jiachen Chang[a,b], Chi Jiang[a,b], and Yang Chen[a,b,*]

[a] Shanghai Key Laboratory of Multidimensional Information Processing, East China Normal University, Shanghai 200241, China

[b] School of Information and Electronic Engineering, East China Normal University, Shanghai 200241, China

*Correspondence to: ychen@ce.ecnu.edu.cn

## Abstract

Microwave frequency measurement calls for wide bandwidth, high accuracy, multi-tone operation and rapid response. Frequency-to-time mapping (FTTM) based on stimulated Brillouin scattering can quickly give an unambiguous panorama of the electromagnetic environment, but only with MHz-level accuracy. Frequency-to-frequency mapping (FTFM) based on an optical frequency comb-assisted frequency downconversion can give a kHz-level portrait of each tone, but suffers from comb-order and sideband ambiguities, dead zones, and intermediate-frequency (IF) aliasing. Since the signal frequency locations are unknown, the receiver must capture the whole IF range up to half the comb spacing, even when only a few tones are present. In this work, we propose a novel microwave frequency measurement scheme employing the two complementary methods: the FTTM panorama shows where the signals are, and the panorama-guided FTFM portrait gives their precise frequencies. Exploiting this complementarity, the coarse frequencies from the panorama configure the comb before the fine measurement. The ambiguities, dead zones, and IF aliasing are then avoided in advance, and the receiver only captures narrow windows where signals exist. Wideband, accurate measurement thus needs only a low sampling rate and less data, and all processing runs in real time on a field-programmable gate array. With a receiver having only a 56-MHz instantaneous bandwidth, the system covers a 90-GHz range, verified equivalently with signals up to 45 GHz, with a fine root mean square error of 8 kHz. With a 2-kHz frequency resolution, it resolves two tones 10 kHz apart. A coarse-plus-fine measurement takes about 0.4 ms. For hopping signals, at least 96% of the shots succeed within 1 ms, even when the comb spacing switches automatically. Over-the-air tests at 12–32 GHz further confirm the operation with a real wireless link.

## 1. Introduction

Fast, accurate, and wideband microwave frequency measurement (MFM) is essential for cognitive radio, radar, and electronic warfare systems [1–3]. These systems are typically required to support wide frequency coverage, accurate multi-tone measurement, and rapid response to frequency-agile emitters. There is also a rapidly growing demand for compact, low-power hardware that can be efficiently deployed on various mobile platforms. While electronic receivers achieve high measurement accuracy via advanced digital signal processing techniques, their performance is fundamentally constrained by the well-recognized trade-off between analysis bandwidth and processing speed. For example, a state-of-the-art benchtop signal analyzer covers up to 50 GHz or higher, but over most of this range, its accuracy is guaranteed only at slow sweep rates of about 100 MHz/ms [4]. Photonic approaches offer instantaneous bandwidths of tens to hundreds of GHz and fast analysis, together with immunity to electromagnetic interference [5]. Their accuracy, however, is much lower, typically at the MHz level, and most implementations rely on oscilloscopes (OSCs) or electrical spectrum analyzers (ESAs) with offline post-processing. The key challenge, therefore, is to combine the broad bandwidth of photonics with the high accuracy and compact size of electronic processing.

Photonics-assisted MFM methods fall into four groups according to what the frequency is mapped to: frequency-to-power mapping (FTPM), frequency-to-space mapping (FTSM), frequency-to-time mapping (FTTM), and frequency-to-frequency mapping (FTFM). FTPM [6–8] maps the frequency to a power ratio through an amplitude comparison function (ACF), which makes the measurement simple and fast. However, a wider range requires a flatter ACF, which lowers the accuracy [7,8]. When several tones are present, the measured power ratio mixes their contributions and cannot separate them, so FTPM is mainly used for single tones. FTSM separates tones into parallel channels [9,10], but its hardware grows with the number of channels. In contrast, FTTM and FTFM naturally support multiple tones, and their strengths are complementary. Dispersion-based FTTM [11–15] analyzes tens to hundreds of GHz on a nanosecond scale, but the resolution of most implementations remains at hundreds of MHz to a few GHz. In these schemes, once the chirp rate matches the dispersion, the resolution is about the inverse of the chirp period, so a finer resolution needs a longer chirp. For a fixed bandwidth, a longer chirp corresponds to a lower chirp rate and thus the system needs a larger dispersion. A recirculating fiber loop can provide very large dispersion values, but for a fixed chirp period, it narrows the analysis bandwidth [11,12]. Duty-cycle operation can recover the bandwidth, but it only allows intermittent observation of the signal under test (SUT), making it difficult to capture the signal fully and continuously [11,12]. Moreover, the output pulses are only a few to tens of picoseconds wide [11–15], so capturing them requires expensive detection and sampling hardware with tens of GHz of bandwidth. The FTTM scheme based on optical frequency-sweeping and filtering [16–24] maps each spectral tone to a distinct pulse time instant within a single sweep period. This operation rapidly delivers a wideband, fully unambiguous panorama of the target spectrum. The filter is usually a stimulated Brillouin scattering (SBS) gain spectrum [16–21] or a microresonator [22–24]. For a fixed sweep rate $k$, its resolution is set by the pulsewidth $\Delta\tau$, as a pulse covers a frequency span of $k\Delta\tau$. Since $\Delta\tau$ depends on both $k$ and the filter bandwidth, the filter bandwidth can be optimized for each $k$ to give the narrowest pulse, and under fast sweeping, a broader filter can even give a narrower pulse [17]. Recently reported schemes reach instantaneous bandwidths of up to about 60 GHz, but their errors remain at the level of tens of MHz [18,24]. With a slow sweep and a narrow SBS filter, FTTM alone can reach an error within ±1 MHz, but each sweep then takes about 0.1 s [16]. Most of these implementations generate the swept optical signal by modulating an electrical chirp signal from an arbitrary waveform generator (AWG) onto a single optical carrier [17–22]. Their sweep range is thus limited by the bandwidth of the AWG, which is expensive and bulky. Many of these schemes further require a reference pulse in every sweep period to define the time origin. This reference pulse is produced either by adding a known radio-frequency (RF) tone [16,17,25] or, without an extra source, from the optical carrier [21,22,26], an on-chip comb line [24] or the sweep signal itself [20,23]. In all cases, it occupies part of each sweep period, and any signal mapped to the same time slot will be masked, thus reducing the system’s usable measurement range.

FTFM [27–29] takes a different route. It uses optical frequency combs (OFCs) as multi-wavelength local oscillators (LOs), which down-convert each input tone to an intermediate frequency (IF). A low-speed electronic receiver can then analyze each IF finely, giving a distinct spectral portrait of every tone with kHz-level or better accuracy. However, with a single OFC, the IF only gives the distance from a sideband to its nearest comb line, which causes four problems: the comb order is ambiguous, the side of the sideband is ambiguous, a sideband on or midway between two comb lines falls into a dead zone, and tones with equal or similar IFs overlap, which is called IF aliasing. To resolve these problems, FTFM schemes use two or three OFCs [27–29] with slightly different line spacings. Because the line spacings differ, the same tone gives a different IF with each OFC. Comparing these IFs resolves the comb order and which side of the comb line the tone lies on, and a tone that falls in a dead zone or suffers IF aliasing in one OFC can still be measured with another. Using multiple OFCs, however, makes the system more complex and introduces new problems. When a tone lies near the middle of two adjacent comb lines, one OFC may find it nearer the lower line and the other nearer the upper line, so the two OFCs give different comb orders. This is resolved by comparing IF powers [27], cross-checking two pairs of IFs [28], or adding a third OFC [29]. With multiple tones, the IFs from different OFCs must also be paired correctly. In general, these methods resolve the problems only after the IFs are captured. They need extra OFCs, as well as extra processing such as comparing IF powers or simulating spectra. Moreover, since the tone frequency locations are unknown before the measurement, the receiver must cover the whole IF band from DC to half the comb spacing. A 10-GHz comb spacing, for example, requires digitizing, storing and processing a 5-GHz band, which demands high-speed or multichannel sampling hardware [30] and heavy data processing even when only a few tones are present.

To improve the measurement, two mapping methods can be combined, or one method can be used twice with different parameters, in a two-step (coarse–fine) measurement [9,25,26,31,32]. In two-step FTPM, a wide-range ACF first finds the sub-band in which the signal lies, and a steeper ACF covering only this sub-band then measures it more accurately [31,32]. FTTM–FTPM schemes locate the signals by FTTM and refine them by FTPM. For example, Ref. [9] combines an FTTM mode and a machine-learning-calibrated FTPM mode on a silicon chip, and reaches a root-mean-square (RMS) error of 14.13 MHz over 1–40 GHz. In Ref. [26], the FTTM result sets an electrical LO, which down-converts the SUT into the steep region of an ACF constructed by a Fano-resonator. An error of ±0.59 MHz is obtained after neural-network compensation. Two-step schemes have also been built entirely with FTTM. A fast, wide sweep first locates the signals, and a slower, narrower sweep around them then measures them more accurately [25]. Since the fine step still relies on amplitude comparison or swept filtering, these schemes only achieve MHz or sub-MHz level accuracy, and most implementations depend on OSC sampling and offline processing.

Since FTTM is fast but coarse, and FTFM is accurate but ambiguous, combining them in a coarse-then-fine and panorama-to-portrait measurement is a natural choice. A simple verification has been recently demonstrated by us, with a fixed comb spacing [33]. More importantly, in the existing two-step schemes, the coarse step only acts as a selector that picks a band, LO frequency or sweep range, or helps to resolve ambiguities after the measurement [33], while the fine step still follows conventional operation. In comparison, the coarse step can do more: it can act as a scheduler, which reconfigures the fine step hardware prior to measurement to actively avoid ambiguities, dead zones and IF aliasing instead of correcting them afterwards. It also guides the receiver to capture only a few narrow windows around the expected IFs. Unwanted beats between sidebands and non-target comb lines are thus blocked from the start, and even a wideband capture can tell them apart, because their positions are known in advance.

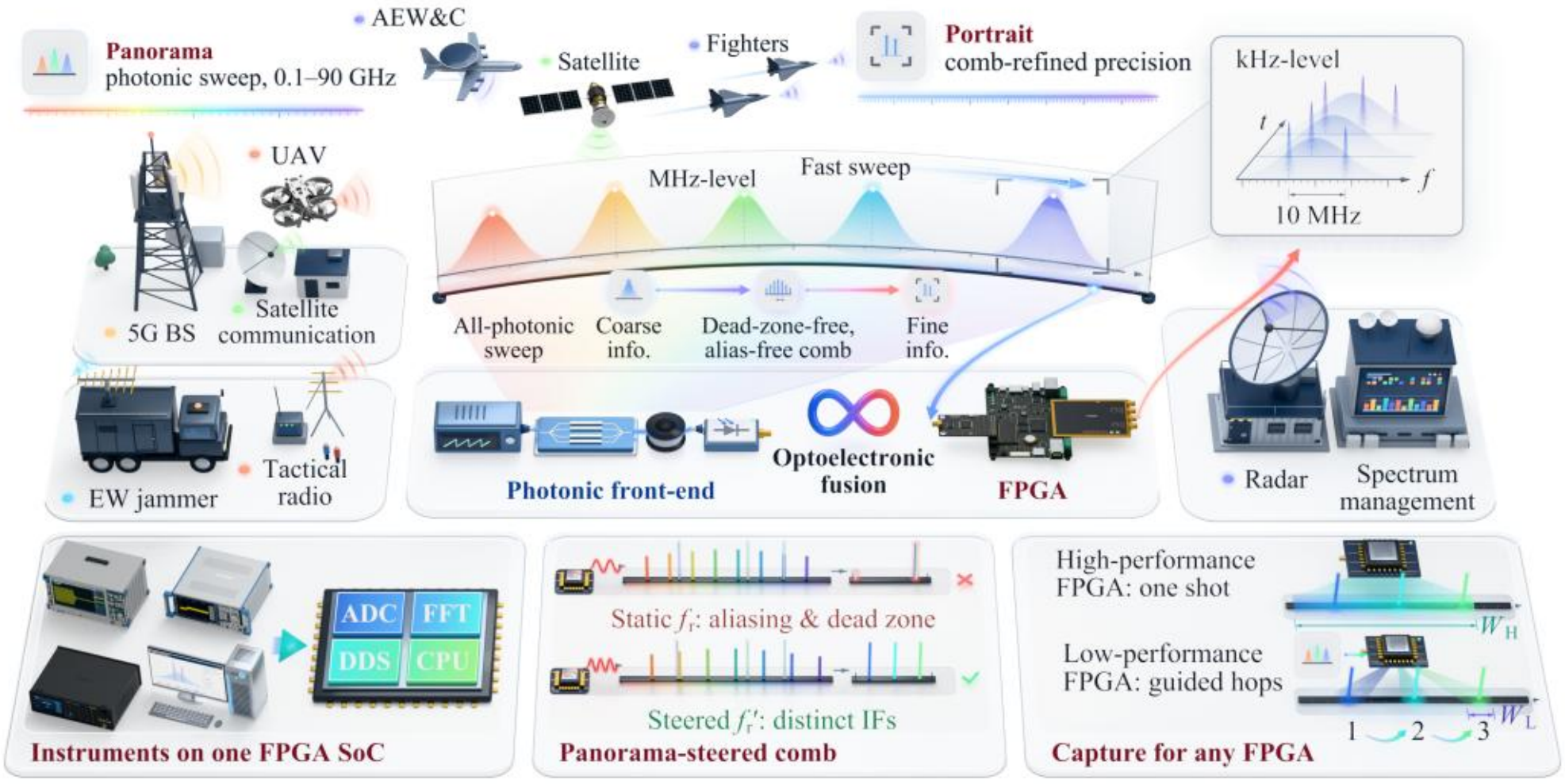

**Fig. 1.** Concept and typical application scenarios of panorama-guided portrait measurement. Top: a photonic sweep gives an MHz-level panorama over a 90-GHz range and guides the OFC to draw a kHz-level portrait of each tone. Middle: the all-photonic sweep provides coarse information, which steers a dead-zone-free, alias-free OFC to obtain fine information, with the photonic front-end and the FPGA fused into an optoelectronic system. Bottom left: one FPGA SoC replaces benchtop instruments. Bottom middle: a static comb spacing $f_r$ causes IF aliasing and dead zones, which are removed by steering the spacing to $f_r'$ guided by the panorama. Bottom right: a high-performance FPGA captures all IFs in one wide window, whereas a low-performance FPGA hops between narrow windows (1→2→3) in turn. $W_H$ and $W_L$, widths of the wide and narrow capture windows; AEW&C, airborne early warning and control; UAV, unmanned aerial vehicle; BS, base station; EW, electronic warfare; SoC, system on chip; FPGA, field-programmable gate array; ADC, analog-to-digital converter; DDS, direct digital synthesizer; FFT, fast Fourier transform; CPU, central processing unit; OFC, optical frequency comb; IF, intermediate frequency.

Based on this idea, we propose an MFM scheme in which FTTM based on SBS schedules OFC-based FTFM, realizing panorama-guided portrait measurement as shown in Fig. 1. A swept laser (SL) directly provides an effective sweep of about 90 GHz, so no wideband AWG is needed. The laser also outputs a synchronization signal in every sweep period, so pulse time instants can be determined without a reference pulse. A field-programmable gate array (FPGA) generates a comb LO that drives the optical modulators to produce the OFC, so the comb spacing equals the frequency of the comb LO. From the coarse estimates, the FPGA chooses a comb spacing free of dead zones and IF aliasing. It further identifies, for each tone, the nearest comb line and the side of that line on which its sideband resides, and then directs a narrowband receiver to the expected IFs. A wideband receiver can capture all IFs at once, and a narrowband one visits them in turn, so the same architecture suits both expensive wideband FPGA platforms and cost-effective narrowband ones. In the experiment, the SUT is mapped to low-frequency electrical pulses by FTTM and to IFs by OFC-assisted down-conversion. An FPGA-based sampling and processing unit with an AD9361 receiver having a 56-MHz instantaneous bandwidth then samples and processes these signals. The photonic front-end and the sampling and processing unit measure frequencies over a 90-GHz range with kHz-level accuracy, verified with an equivalent method using signals up to 45 GHz. Experimental results show that the system can resolve two tones 10 kHz apart at a 2-kHz resolution, complete a measurement shot (one coarse step followed by one fine step) in about 0.4 ms at a 60-kHz resolution, and track frequency-hopping signals over 1–40 GHz with one shot every 1 ms, with at least 96% of the shots succeeding within 1 ms. Over-the-air tests at 12–32 GHz further verify the system with a real wireless link.

## 2. Principle

Figure 2 shows the schematic of the proposed system. The SUT is split by an electrical coupler (EC1) into two links. The upper, coarse measurement link performs SBS-based swept FTTM, and the lower, fine measurement link performs OFC-assisted down-conversion. We call one complete measurement a shot: the coarse link first locates all tones of the SUT roughly, and the fine link then measures all of them precisely. An FPGA-based sampling and processing unit samples the outputs of both links, computes the frequencies, and controls the comb. It consists of an XC7Z020 core board, an AD9361 transceiver and an AD9481 analog-to-digital converter (ADC), all controlled by the XC7Z020. The sampling and processing unit also generates the comb LO, tunable over 8–10 GHz, whose frequency sets the OFC spacing $f_{\mathrm{r}}$. As the AD9361 cannot output such high frequencies, an electrical mixer mixes the 0.5–2.5 GHz output of the AD9361 with a fixed 7.5-GHz LO from a custom frequency synthesizer built on a TI LMX2594 chip, and the output 8–10 GHz signal serves as the comb LO.

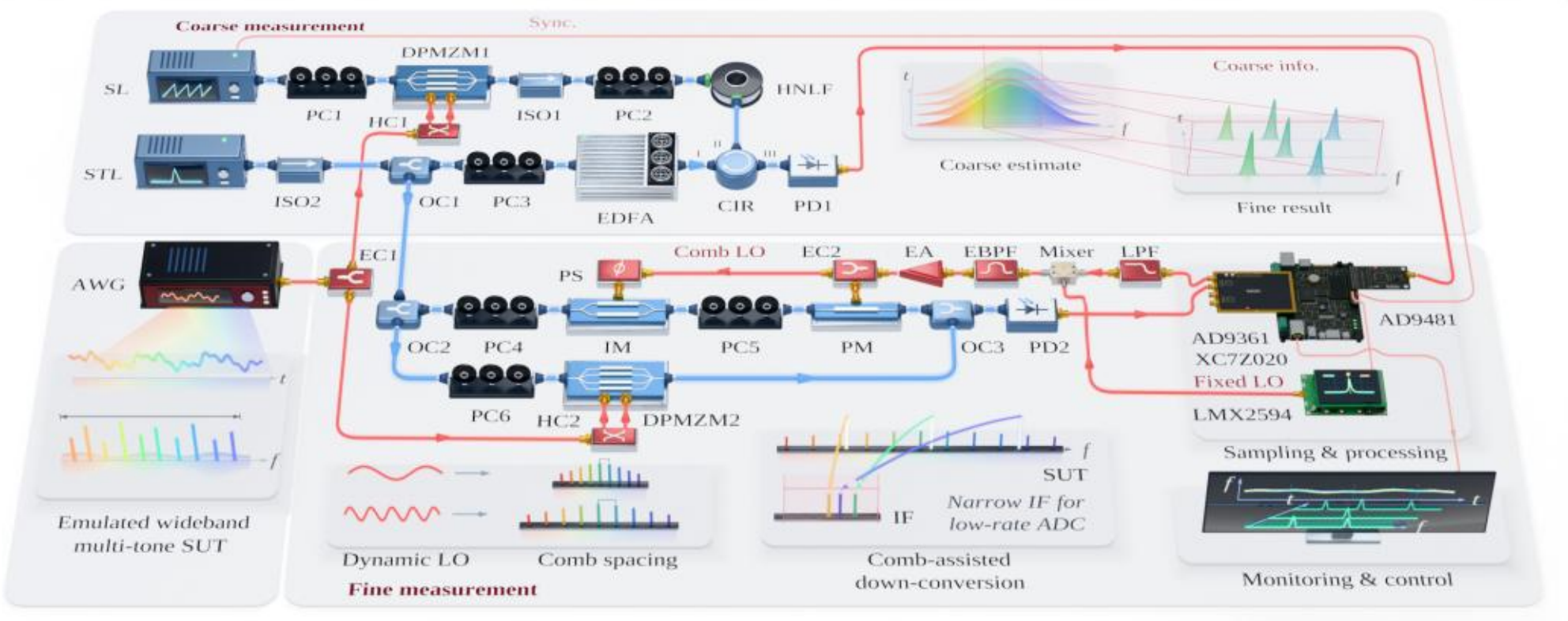

**Fig. 2.** Schematic of the proposed system. The upper and lower parts are the coarse and fine measurement links, respectively. The sampling and processing unit (XC7Z020, AD9361 and AD9481) samples both links and generates the comb LO. SL, swept laser; STL, single-frequency tunable laser; AWG, arbitrary waveform generator; PC, polarization controller; ISO, isolator; DPMZM, dual-parallel Mach–Zehnder modulator; HC1 and HC2, 90° hybrid couplers; HNLF, highly nonlinear fiber; EDFA, erbium-doped fiber amplifier; CIR, optical circulator; OC, optical coupler; IM, intensity modulator; PM, phase modulator; PS, phase shifter; EC1 and EC2, electrical couplers; EA, electrical amplifier; EBPF, electrical bandpass filter; LPF, low-pass filter; PD, photodetector; SUT, signal under test; LO, local oscillator; Sync., synchronization signal.

### 2.1 Panorama: sweep-based coarse measurement

The coarse measurement link performs FTTM with a fixed SBS gain spectrum as the filter. The SUT is carried by a swept optical carrier, so each tone passes the gain spectrum at a time instant determined by its frequency and produces a low-speed electrical pulse.

In Fig. 2, the SL provides the swept optical carrier, whose frequency changes linearly with time at a sweep rate $k$. The carrier is injected into the optical input of a dual-parallel Mach–Zehnder modulator (DPMZM1), and the SUT is applied to its two RF ports through a 90° hybrid coupler (HC1). DPMZM1 works as a carrier-suppressed single-sideband (CS-SSB) modulator, so each tone produces one swept sideband, offset from the carrier by the tone frequency. The light then passes an optical isolator (ISO1) and enters one end of a highly nonlinear fiber (HNLF). The output of the single-frequency tunable laser (STL) is amplified by an erbium-doped fiber amplifier (EDFA) and fed into the opposite end of the HNLF through ports I and II of the optical circulator (CIR). This counter-propagating pump creates a narrow SBS gain spectrum at a fixed frequency. When a swept sideband passes the gain spectrum, it is amplified into an optical pulse, which leaves through port III of the CIR and is detected by a photodetector (PD1). The pulse time instant shifts in proportion to the tone frequency, and a multi-tone SUT produces several pulses in one sweep period.

The SL outputs a synchronization signal in every sweep period, from which the start time of each sweep is readily obtained. Unlike the schemes that use a reference pulse [16,17,21,22,24–26], our scheme needs no reference tone, and no part of the sweep period is occupied by a reference pulse. If the pulse of the $i$th tone appears at the time instant $t_i$, its coarse frequency is

$$f_{\mathrm{coarse},i} = kt_i \tag{1}$$

Since the gain spectrum is placed in the middle of the sweep band, we take the middle of each sweep period as the time origin, so that a period of length $T$ runs from $-T/2$ to $T/2$. Negative and positive $t_{\mathrm{i}}$ then correspond to the lower and upper sidebands.

The frequency resolution in the coarse measurement is defined as $\delta f_{\mathrm{coarse}} = k\Delta\tau$. It is set by the full width at half maximum (FWHM) $\Delta\tau$ of the generated pulse when the sweep rate $k$ is fixed. $\Delta\tau$ is jointly determined by the sweep rate $k$ and the SBS gain bandwidth $B$ [17]. For any sweep rate $k$, there exists an optimal filter bandwidth. In particular, at high sweep rates, the SBS gain bandwidth even needs to be broadened to achieve the best measurement performance. Since, under the sweep parameters used in this work, the SBS gain bandwidth excited in the HNLF already yields a relatively narrow pulse width and good frequency resolution, and since the focus of this work is the deep integration of FTTM and FTFM, we do not manipulate the SBS gain spectrum here.

## 2.2 Portrait: comb-based fine measurement and frequency recovery

In the fine measurement link, the rest of the STL output is split into two branches. In one branch, an intensity modulator (IM) and a phase modulator (PM) are cascaded and both driven by the comb LO, with a phase shifter (PS) setting the RF phase difference between them. They generate an OFC whose line spacing $f_{\mathrm{r}}$ equals the frequency of the comb LO. The number and flatness of the usable comb lines depend jointly on the modulation indices of both modulators, the IM bias and the RF phase difference [34]. In the other branch, the SUT is applied to DPMZM2 through a second 90° hybrid coupler (HC2) and modulates the light in DPMZM2 in a CS-SSB manner, which produces one sideband per tone.

The two branches are combined at PD2. The beat between each sideband and its nearest comb line gives an IF

$$f_{\mathrm{IF},i} = \left| f_{\mathrm{sut},i} - n_i f_{\mathrm{r}} \right| \tag{2}$$

where $f_{\mathrm{sut},i}$ is the frequency of the $i$th tone, which equals the offset of its sideband from the optical carrier, and $n_i$ is the order of the comb line nearest to that sideband. The carrier is taken as the 0th comb line. As all comb lines are equally spaced, every IF is at most $f_{\mathrm{r}}/2$.

Since the IF only gives the magnitude of a frequency difference, four problems arise. First, the order $n_i$ is unknown (comb-order ambiguity). Second, the side of the sideband relative to its comb line is unknown (sideband ambiguity). Third, a sideband on a comb line gives an IF near zero that is hard to detect, and a sideband midway between two lines gives an IF near $f_{\mathrm{r}}/2$ that leaves the nearest line uncertain (dead zones). Fourth, tones with equal or similar IFs overlap (IF aliasing).

The coarse measurement and the tunable comb address these problems together. The coarse estimates give the order and the side. The sampling and processing unit rounds $f_{\mathrm{coarse},i}/f_{\mathrm{r}}$ to the nearest integer to obtain the order $n_i$ of the comb line closest to the coarse frequency, and recovers the frequency as

$$f_{\mathrm{sut},i} = \begin{cases} n_i f_{\mathrm{r}} + f_{\mathrm{IF},i}, & f_{\mathrm{coarse},i} \geq n_i f_{\mathrm{r}} \\ n_i f_{\mathrm{r}} - f_{\mathrm{IF},i}, & f_{\mathrm{coarse},i} < n_i f_{\mathrm{r}} \end{cases} \tag{3}$$

Two distances are critical for each tone: its distance to the nearest comb line, and its distance to the midpoint between this line and the next one. The first equals the IF, and the second equals $f_r/2 - \mathrm{IF}$. If the magnitude of the coarse error, $|\varepsilon_i|$ with $\varepsilon_i = f_{\mathrm{coarse},i} - f_{\mathrm{sut},i}$, exceeds the first, the estimate can fall on the other side of the comb line, and if it exceeds the second, the estimate can fall closer to the neighboring line. In both cases, Eq. (3) gives a wrong frequency. Both distances must therefore exceed the coarse error:

$$\left|\varepsilon_i\right| < f_{\mathrm{IF},i} < \frac{f_{\mathrm{r}}}{2} - \left|\varepsilon_i\right| \tag{4}$$

This condition also keeps the IF out of the dead zones. The coarse error is random and cannot be set, but both distances change with $f_{\mathrm{r}}$, so Eq. (4) can be met by tuning $f_{\mathrm{r}}$. Tuning $f_{\mathrm{r}}$ also shifts the IFs of different tones relative to one another, so IF aliasing can be avoided as well, as long as these IFs are kept sufficiently apart.

The frequency resolution in the fine measurement is $\Delta f_{\mathrm{res}} = f_{\mathrm{ADC}}/N$, where $f_{\mathrm{ADC}}$ is the sampling rate and $N$ is the number of samples in one capture, which lasts $N/f_{\mathrm{ADC}}$. A larger $N$ refines the resolution but lengthens the capture.

## 2.3 Panorama-guided selection of the comb spacing

Before each fine measurement, the sampling and processing unit uses the coarse estimates to choose $f_{\mathrm{r}}$ so that all four problems of Section 2.2 are avoided. Figure 3 illustrates how to select an $f_{\mathrm{r}}$ free of dead zones and IF aliasing, with the flowchart given in Fig. 3(a). A suitable $f_{\mathrm{r}}$ keeps the IF of each tone out of the dead zones and keeps the IFs of different tones apart to avoid IF aliasing. To check this before the fine measurement, the sampling and processing unit computes the IF of each tone from its coarse frequency given by the panorama, denoted $\hat{f}_{\mathrm{IF},i}$. The current comb spacing is kept if the computed IFs satisfy

$$\begin{cases} f_{\min} + \bar{\varepsilon} \leq \hat{f}_{\mathrm{IF},i} \leq f_{\mathrm{r}}/2 - \bar{\varepsilon} \\ \left|\hat{f}_{\mathrm{IF},i} - \hat{f}_{\mathrm{IF},j}\right| \geq \Delta f_{\mathrm{res}} + 2\bar{\varepsilon} \end{cases} \tag{5}$$

where $i$ and $j$ index two different tones, $\bar{\varepsilon}$ is a guard margin, and $f_{\min}$ is the lowest IF that the receiver can reliably detect. The first inequality keeps the IF of each tone away from both dead zones, near its comb line, and near the midpoint $f_{\mathrm{r}}/2$. The second keeps the IFs of any two different tones at least $\Delta f_{\mathrm{res}}$ apart, so that the fine measurement can resolve them. Both include a guard margin against the coarse error: $\bar{\varepsilon}$ for one IF and $2\bar{\varepsilon}$ for the difference of two IFs, with $\bar{\varepsilon}$ chosen larger than $|\varepsilon_i|$ from its measured statistics. This margin also ensures that the coarse frequencies give the correct comb order and sideband.

If Eq. (5) is violated, as indicated by the first “No” branch in Fig. 3(a), $f_{\mathrm{r}}$ must be changed. Instead of searching the comb-LO tuning range point by point, the sampling and processing unit excludes the unusable values of $f_{\mathrm{r}}$ directly. From the coarse estimates, it calculates the values of $f_{\mathrm{r}}$ that would put a tone into a dead zone or make two tones alias, and widens each by a guard band ($\bar{\varepsilon}$ for a dead zone and $2\bar{\varepsilon}$ for aliasing). These are the danger zones, shown in the upper right of Fig. 3(a). The rest of the 8–10 GHz tuning range forms the safe zones, and $f_{\mathrm{r}}$ is set to the center of the widest safe zone, which leaves the largest margin for the coarse error. With many tones, no safe zone may remain. All guard bands are then shrunk by the same factor until one appears, as indicated by the second “No” branch in Fig. 3(a). A tone with a large coarse error may then fall into a dead zone or alias, though $f_{\mathrm{r}}$ still stays as far as possible from all danger zones. This case becomes rarer if the coarse error is reduced, which narrows the danger zones, or if the $f_{\mathrm{r}}$ range is widened. As only the positions of the danger zones are computed, instead of every value of $f_{\mathrm{r}}$, the selection runs on the FPGA in real time before each measurement.

To illustrate the selection, Fig. 3(b) gives an example with tones at 7.0, 7.8, 10.6 and 12.6 GHz and an $f_{\mathrm{r}}$ range of 8–10 GHz. At the current spacing of 8.4 GHz, the 12.6-GHz tone lies midway between two comb lines, in a dead zone. The algorithm finds one dead zone and three aliasing zones in this range and selects 9.5 GHz, the center of the widest safe zone (9.2–9.8 GHz). The four IFs then become 2.5, 1.7, 1.1 and 3.1 GHz, well separated from each other.

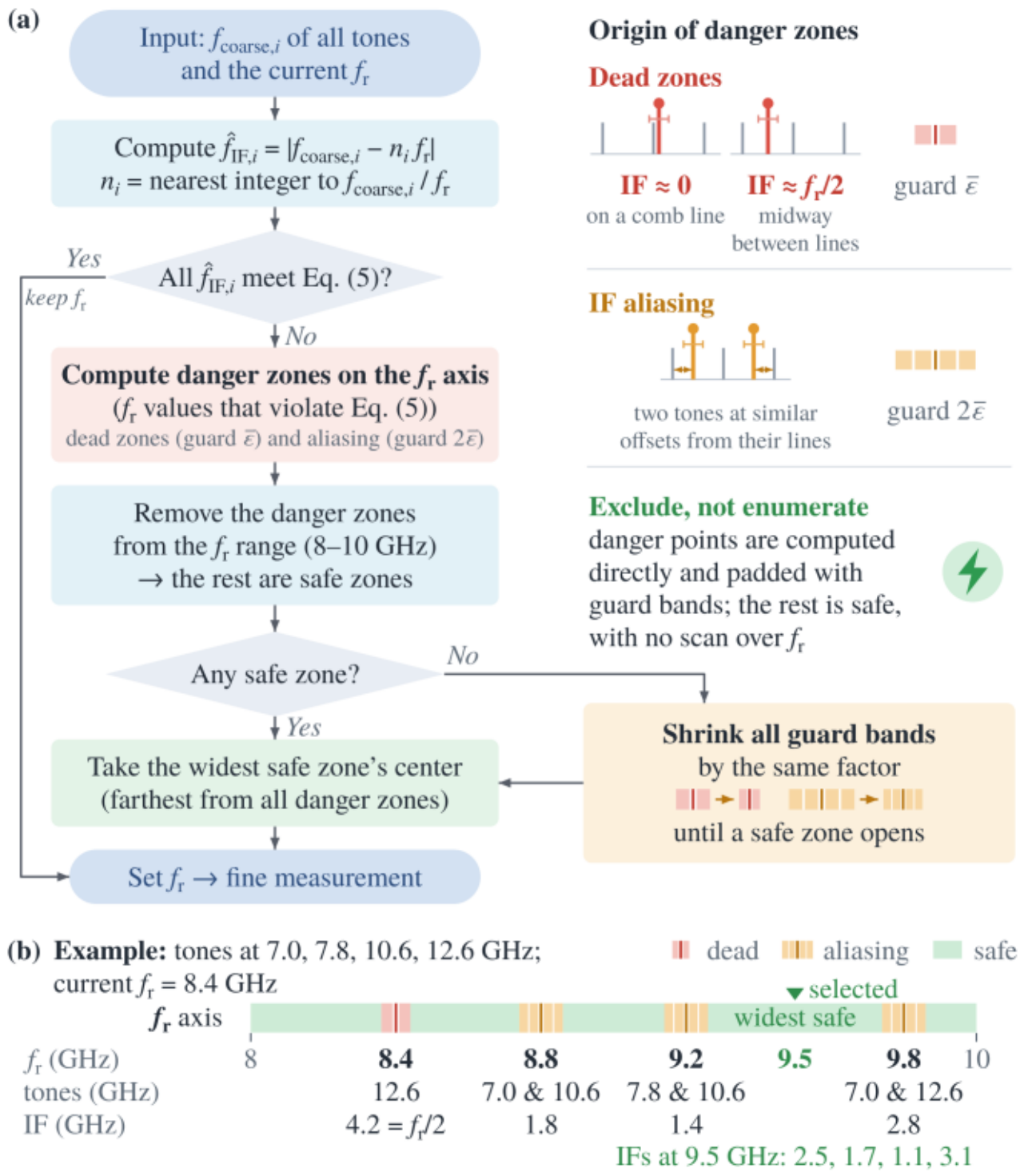

**Fig. 3.** Comb-spacing selection. (a) Flowchart, with the right panels illustrating the origin of the dead zones and IF aliasing, each with its guard band. (b) Example with four tones, showing the danger and safe zones along the $f_r$ axis and, below each danger zone, the tones that cause it and their IF.

# 3. Experiment and results

## 3.1 Experimental setup

To verify the scheme, we built the system in Fig. 2 with commercial components and a few custom boards. In the coarse link, the SL sweeps over 1550.9–1551.7 nm (about 100 GHz) with a period of 50 μs (20 kHz), giving a sweep rate of $k$ = 2 GHz/μs. Only the linear middle part of each sweep, about 90 GHz wide, is used. The STL (ID Photonics CoBriteDX1-1C-H01-FA) has an output power of 16 dBm at 193.251 THz. Part of its output, amplified by an EDFA (Max-Ray Photonics EYDFA-C-HP-BA-33-SM-MO), pumps the 201.9-m HNLF, while the rest feeds the fine link, where an IM (Fujitsu FTM7938EZ) and a PM (Conquer KG-PM-15-10G-PP-FA) generate the OFC. Both DPMZMs are CS-SSB modulator modules with built-in bias control (HLT Optical Technology HLT-TR-IQ-40-IQ-1-FA). EC1 (Talent Microwave RS2W10400-K, 1–40 GHz) splits the SUT between the two links, and in each link a 90° hybrid coupler (HC1 or HC2, Talent Microwave TBG-20400-3K-90, 2–40 GHz) feeds the SUT to the two RF ports of the DPMZM with a 90° phase difference. Although the relevant devices have a nominal operating frequency of up to 40GHz, experimental verification has shown that they can still operate normally beyond the nominal range up to 45GHz.

The comb LO must be tunable over 8–10 GHz and set by the same FPGA that computes the frequencies. It is therefore produced by mixing a fixed 7.5-GHz LO from a custom TI LMX2594-based synthesizer (0.1–10 GHz) with a tunable 0.5–2.5 GHz signal from the transmit (TX) channel of the AD9361 in a mixer (Narda-MITEQ M30, 2.9–12 GHz). A low-pass filter (LPF, 3.5 GHz) before the mixer suppresses the harmonics and spurs of the AD9361, and an electrical bandpass filter (EBPF, K&L Microwave 11ED10-9514, about 7.9–11.1 GHz) after it removes the unwanted mixing products. A high-power electrical amplifier (EA, JCA Technology JCA1011-450) then amplifies the comb LO, and EC2 (Narda-MITEQ 4456-2, 2–18 GHz) splits it between the IM and the PM, and the PS (Sage Laboratories Model 6705) sets the RF phase difference between them. The high drive power provides large modulation indices for both modulators and hence more usable comb lines [34].

The system is tested with both static and frequency-hopping SUTs. For the static tests, a microwave signal generator (Ceyear 1434G, up to 45 GHz) provides single tones, and an AWG (Keysight M8195A, 64 GSa/s) provides multi-tone signals. For the hopping tests, which need each frequency to last milliseconds, the SUTs come either from a second AD9361 board (70 MHz–6 GHz), separate from the one in the receiver, or from a frequency synthesizer (Chengdu Ximeng LFS11-0220-M, 2–40 GHz).

The sampling and processing unit consists of a Zynq-7020 core board (AMD Xilinx XC7Z020), an AD9361 (Analog Devices) as an FPGA Mezzanine Card module, and an AD9481 (Analog Devices). The AD9481 (8 bit, up to 250 MSa/s, operated at 125 MSa/s here) digitizes the FTTM pulses from PD1 (Finisar, MPRV1331A). This sampling rate suffices because the pulses are tens of nanoseconds wide. The receive (RX) channel of the AD9361 (12 bit) captures the IF from PD2 (Finisar, MPRV1331A, 31 GHz) in a window of $W_{\mathrm{L}}$ = 56 MHz, the maximum passband of its analog filters at the 61.44-MSa/s IQ sampling rate [35]. The receiving LO of the AD9361 (AD9361 RX-LO), which sets the window center, tunes from 70 MHz to 6 GHz. Accordingly, $f_{\mathrm{min}}$ in Eq. (5) is set to 70 MHz. All processing, including pulse timing, frequency recovery, comb-spacing selection and device control, runs on the FPGA. Optical spectra are recorded with an optical spectrum analyzer (OSA, ANDO AQ6317B) for illustration only.

## 3.2 Tunable optical frequency comb

Figure 4 shows the generated OFC when the comb LO is tuned from 8 to 10 GHz in 0.5-GHz steps. The OFC stays centered at 193.251 THz and nearly symmetric, and it broadens as the spacing increases, as shown in Fig. 4(a). For all five spacings shown in Fig. 4(b), 15–17 lines lie within 10 dB of the strongest line. The FPGA can thus set $f_{\mathrm{r}}$ to any value within 8–10 GHz. This range is limited by the filters in the comb-LO chain. To widen this range, the comb LO can be directly generated from the custom LMX2594-based synthesizer, which outputs a clean tone over 0.1–10 GHz. This synthesizer, however, is tuned through a serial interface and switches more slowly than the AD9361 TX output. Therefore, considering the speed of measurement, we choose the mixing method to generate the comb LO.

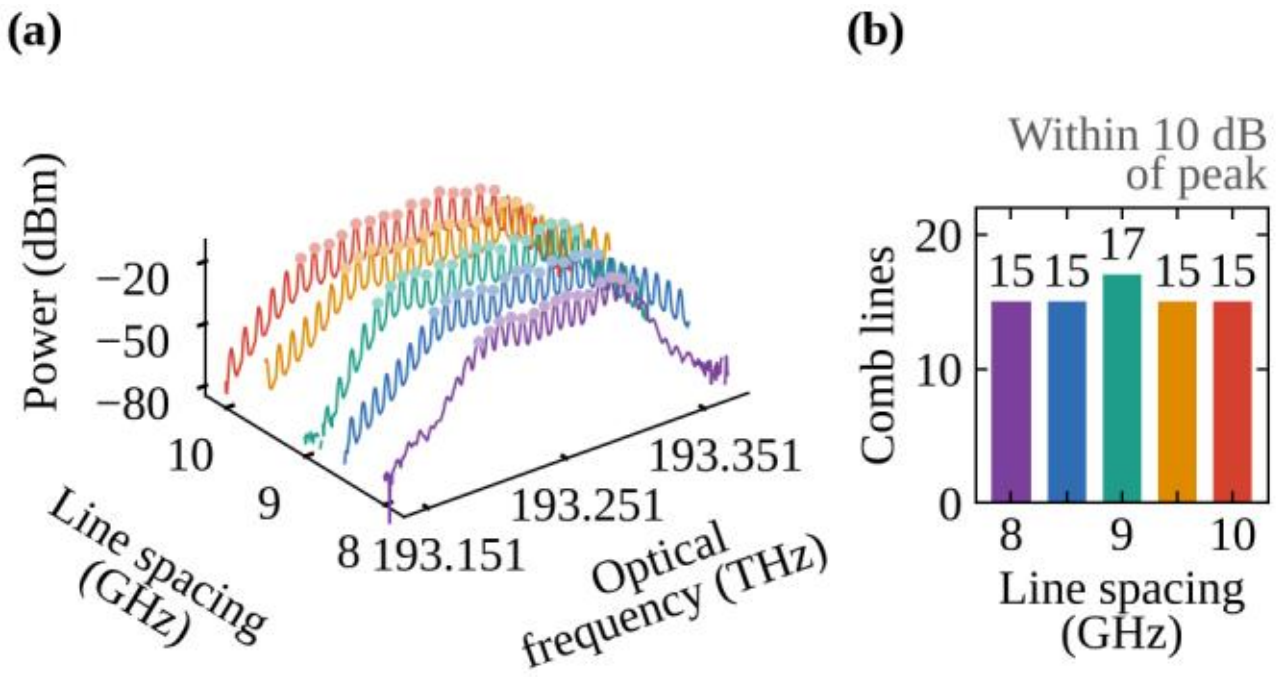

**Fig. 4.** Tunable OFC. (a) Optical spectra as $f_{\mathrm{r}}$ is tuned from 8 to 10 GHz in 0.5-GHz steps, with dots marking the lines within 10 dB of the strongest line. (b) Number of the dotted lines in (a) at each $f_{\mathrm{r}}$.

## 3.3 Panorama: coarse measurement

Because the signal generator (Ceyear 1434G) and the RF components available in the laboratory reach only 45 GHz, the 90-GHz range is verified in two halves. The SBS gain spectrum is placed in the middle of the sweep band, so the time origin of Eq. (1) lies in the middle of the period. The SUT is fed into the −90° or the +90° input port of HC1, with the other port terminated, so that DPMZM1 produces only the lower or only the upper sideband, and the pulse appears in the first or the second half of the period, respectively. Taking $f_{\mathrm{sut}}$ as negative for the lower sideband and positive for the upper one, the two settings cover $f_{\mathrm{sut}}$ from −45 to +45 GHz, the whole 90-GHz sweep band.

Figure 5 shows the optical spectra and the mapped electrical pulses for $f_{\mathrm{sut}}$ from −45 to +45 GHz. In Fig. 5(a) (OSA resolution 0.02 nm), the swept sideband, the strongest band in each trace, moves across the fixed SBS gain spectrum. The weaker steps beside it come from the residual carrier and residual sidebands of other orders, which CS-SSB modulation suppresses but does not remove. They are too weak to produce visible pulses.

Figure 5(b) shows the pulses from PD1, sampled by the AD9481 over one sweep period. As $f_{\mathrm{sut}}$ increases, the pulse moves from the start toward the end of the period. The pulse amplitude decreases toward ±45 GHz, mainly because the components in the link have higher losses at high frequencies, yet even the weakest pulse (59 mV at +45 GHz) is well above the noise. The inset shows an FWHM of about 32 ns, which corresponds to a frequency resolution in the coarse measurement of about 64 MHz at $k = 2$ GHz/μs. Compared with the standard single-mode fiber used in [17] as the nonlinear medium, the HNLF provides a broader SBS gain bandwidth and thus a shorter pulse at the same sweep rate.

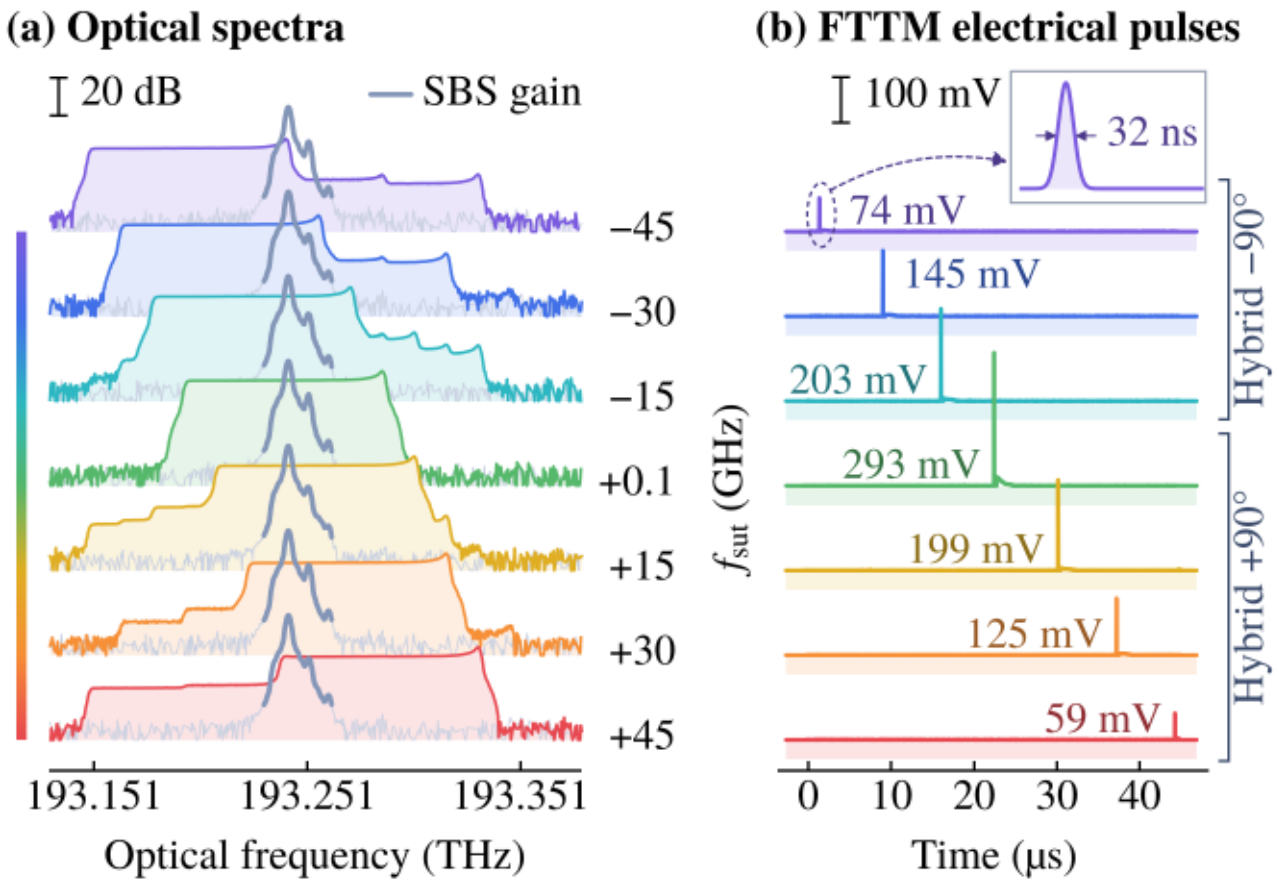

**Fig. 5.** Coarse measurement with the SBS gain spectrum fixed in the middle of the sweep band. (a) Optical spectra of the swept sideband for $f_{\mathrm{sut}}$ from −45 to +45 GHz, together with the SBS gain spectrum. (b) FTTM pulses sampled by the AD9481 within one sweep period (50 μs), with the FWHM of the −45-GHz pulse shown in the inset. SBS, stimulated Brillouin scattering; FTTM, frequency-to-time mapping; FWHM, full width at half maximum.

### 3.4 Portrait: panorama-guided fine measurement

Figure 6 shows four fine measurements at $f_{\mathrm{r}} = 9.5$ GHz, each with the optical spectra (i) and the IF spectra captured by the FPGA (ii). The IFs may lie anywhere from 0 to 4.75 GHz, but the AD9361 captures only a window of $W_{\mathrm{L}} = 56$ MHz at a time, so covering this band blindly would take about 85 windows. Guided by the coarse estimates, the FPGA captures only a window around each computed IF. Since the coarse error can push an IF out of this window, it also captures neighboring windows, whose number and step size are adjustable. Here, the two neighbors are shifted by about half a window to each side. When several computed IFs are close, it slightly adjusts $f_{\mathrm{r}}$ to fit them into one window, which reduces the number of captures. Unwanted beats are also easy to reject: beats between a sideband and the other comb lines lie above $f_r/2$, outside the IF range, whereas beats between sidebands may fall within this range but are much weaker than the IFs. The narrow windows exclude most of them, and even a wideband receiver that captures all IFs in one window of width $W_H$ can tell them apart, because the coarse estimates also predict where these beats fall. As in the coarse measurement, SUTs up to 45 GHz are fed into the −90° or +90° input port of HC2 to test the comb lines on both sides of the carrier, and a sideband below the carrier simply gets a negative order $n_i$.

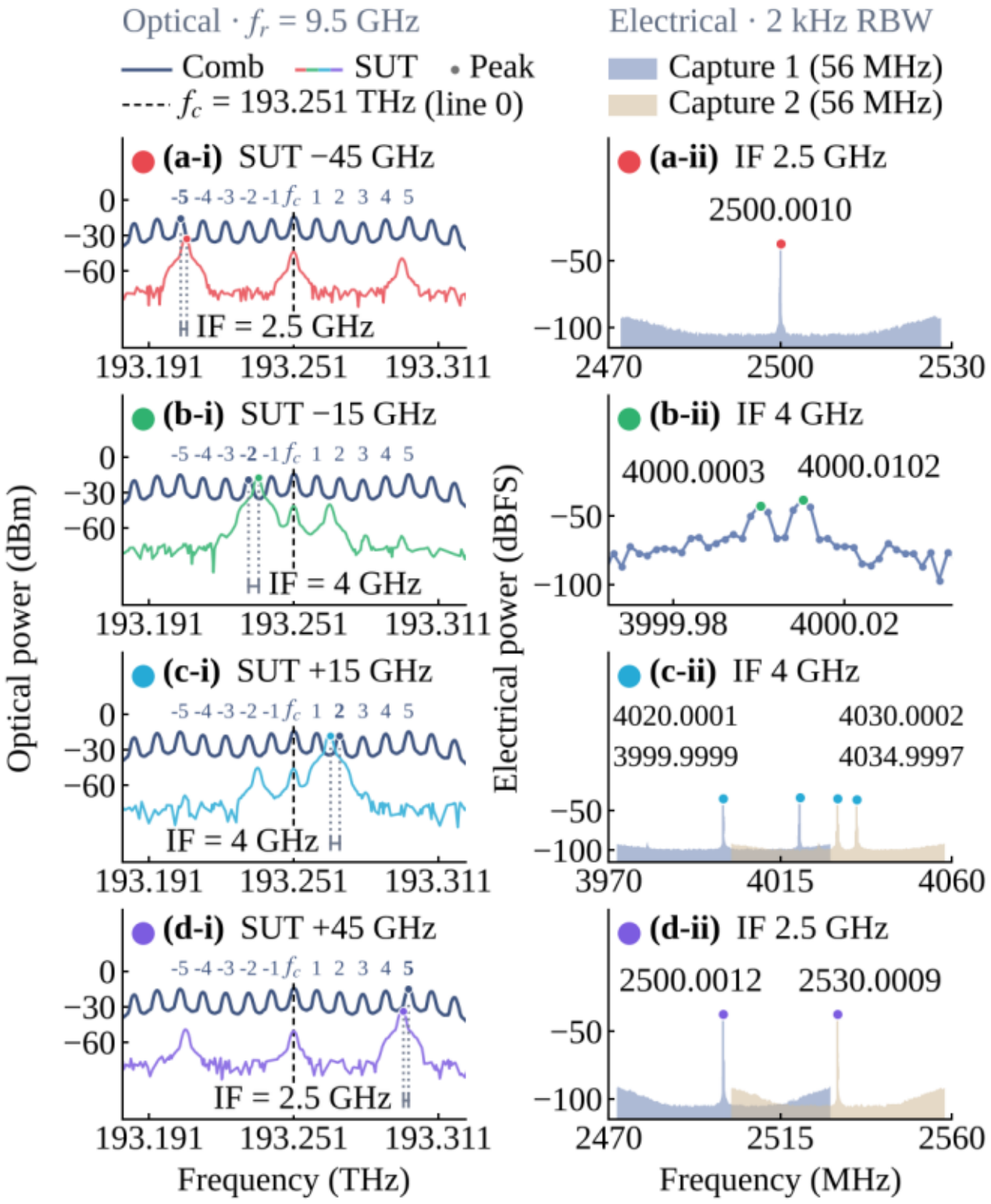

**Fig. 6.** Panorama-guided fine measurement at $f_r$ = 9.5 GHz for four SUTs: (a) a single tone at −45 GHz, (b) two tones 10 kHz apart near −15 GHz, (c) four tones near +15 GHz, and (d) two tones near +45 GHz, generated and measured one by one. (i) Optical spectra of the OFC and the SUT sideband, with the comb-line orders marked above the OFC. (ii) IF spectra captured by the FPGA at a 2-kHz resolution. Only the capture windows that contain tones are shown.

In Fig. 6(a), the coarse estimate of about −45 GHz selects the upper side of the −5th line (−47.5 GHz), and the measured IF of 2500.0010 MHz gives −44999.9990 MHz. In Figs. 6(b) and 6(c), all tones lie within the frequency resolution in the coarse measurement of about 64 MHz, so the coarse step gives only one estimate, and the neighboring windows reveal the unresolved tones. In Fig. 6(b), the upper side of the −2nd line (−19 GHz) is selected. At a 2-kHz resolution (0.5-ms capture, $N$ = 30720), the IFs of 4000.0003 and 4000.0102 MHz give −14999.9997 and −14999.9898 MHz, two tones only 10 kHz apart. In Fig. 6(c), the lower side of the +2nd line (19 GHz) is selected, and the IFs of 3999.9999, 4020.0001, 4030.0002 and 4034.9997 MHz give 15000.0001, 14979.9999, 14969.9998 and 14965.0003 MHz. The last two IFs lie beyond the window centered at about 4000 MHz and are caught by the neighboring window above it. In Fig. 6(d), the two tones near +45 GHz cannot be generated by the AWG (Keysight M8195A, 64 GSa/s), whose output power drops sharply above 25 GHz. They are therefore generated and measured one by one by the microwave signal generator (Ceyear 1434G, up to 45 GHz). The lower side of the +5th line (47.5 GHz) is selected, and the IFs of 2500.0012 and 2530.0009 MHz give 44999.9988 and 44969.9991 MHz. In all four cases, the

order and side are assigned correctly, three windows are captured around each computed IF, and the tones are found in one or two of them, whether the tones are 10 kHz or tens of MHz apart. The slight rise of the noise floor toward the window edges comes from the sigma-delta ADC of the AD9361 and does not affect the measured lines.

## 3.5 Avoiding dead zones and IF aliasing

The fine step works well in the above cases because $f_r$ suits the SUTs. If $f_r$ were fixed, however, a tone could fall in a dead zone and be missed, or two tones could share the same IF and be mistaken for one. Figure 7 shows how changing $f_r$ removes a dead zone and IF aliasing, each in a case with two tones. In Fig. 7(a), $f_r$ is fixed at 9 GHz, so the 9- and 18-GHz tones fall on the 1st and 2nd comb lines, and their IFs are near zero, below the 70-MHz lower limit of the AD9361 receiver. The FPGA thus captures only noise, even in its lowest capture window (70–126 MHz), as shown in the inset of Fig. 7(a). This is a dead zone. In operation, the coarse estimates reveal this problem before the fine step, so the FPGA changes $f_r$ to 9.5 GHz, which moves the IFs to 0.5 and 1 GHz, and both tones are detected, as shown in Fig. 7(b).

In Fig. 7(c), the 6- and 12-GHz tones are both 3 GHz away from their nearest comb lines at $f_r$ = 9 GHz, so their IFs overlap. This is IF aliasing. The IF spectrum alone shows only one line and cannot tell whether it comes from one tone or two, but the coarse step shows two tones, so the FPGA again changes $f_r$ to 9.5 GHz, which separates the IFs to 3.5 and 2.5 GHz, as shown in Fig. 7(d). In both cases, a 0.5-GHz change of $f_r$, guided by the coarse estimates, avoids the problem before the fine measurement.

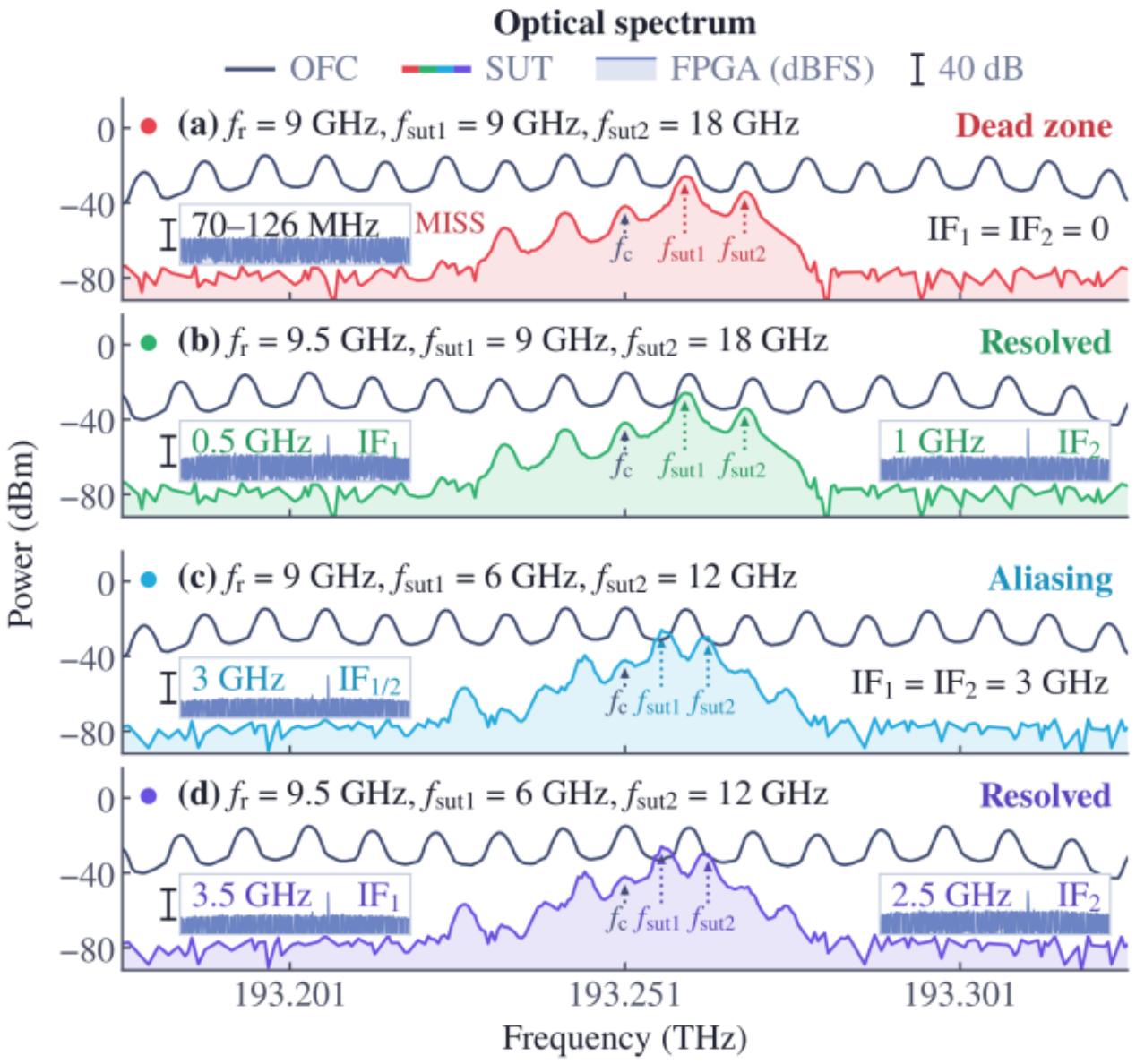

**Fig. 7.** Panorama-guided change of $f_r$ to avoid a dead zone and IF aliasing, each shown with two tones. (a), (b) Tones at 9 and 18 GHz. At $f_r$ = 9 GHz, both IFs are near zero and fall in a dead zone. At $f_r$ = 9.5 GHz, they move to 0.5 and 1 GHz. (c), (d) Tones at 6 and 12 GHz. At $f_r$ = 9 GHz, both IFs are 3 GHz and alias. At $f_r$ = 9.5 GHz, they separate to 3.5 and 2.5 GHz. Insets: IF spectra captured by the FPGA.

## 3.6 Accuracy over the full band

To evaluate the measurement accuracy over the full 90-GHz range, $f_{sut}$ is stepped from −45 to +45 GHz in 1-GHz steps, excluding 0 GHz, and each of the 90 frequencies is measured 200 times. Figure 8 shows the coarse and fine errors, with every five adjacent frequencies grouped into one box for readability. In Fig. 8(a), the overall coarse RMS error is 20 MHz. The error fluctuates widely over the whole range, mainly because of the frequency drift and jitter of the SL and STL, together with timing noise. The guard margin $\bar{\varepsilon} = 60$ MHz is set to three times this RMS error, so it covers almost all coarse errors.

For the fine measurement, $f_r$ is 9.5 GHz, except for the ±19- and ±38-GHz tones, which fall in its dead zones and are measured at $f_r = 10$ GHz. In Fig. 8(b), with $N = 30720$ (0.5-ms capture, 2-kHz resolution in the fine measurement), the overall fine RMS error is 8 kHz. The fine error generally increases with $|f_{sut}|$ for two reasons: the components in the link have higher losses at high frequencies, which lowers the IF signal-to-noise ratio (SNR), and the IF there is referenced to a higher-order comb line, up to the ±4th or ±5th, which multiplies even a small jitter of the comb LO.

In many coarse-error boxes in Fig. 8(a), the median lies on an edge of the box rather than in its middle. This is because the coarse errors are discrete: the AD9481 samples the pulses every 8 ns, which corresponds to 16 MHz at $k = 2$ GHz/μs, so the errors take only values about 16 MHz apart, such as 0, ±16 and ±32 MHz. Most errors in a box therefore share one value, and if this value lies at an edge of the box, the median lies there too.

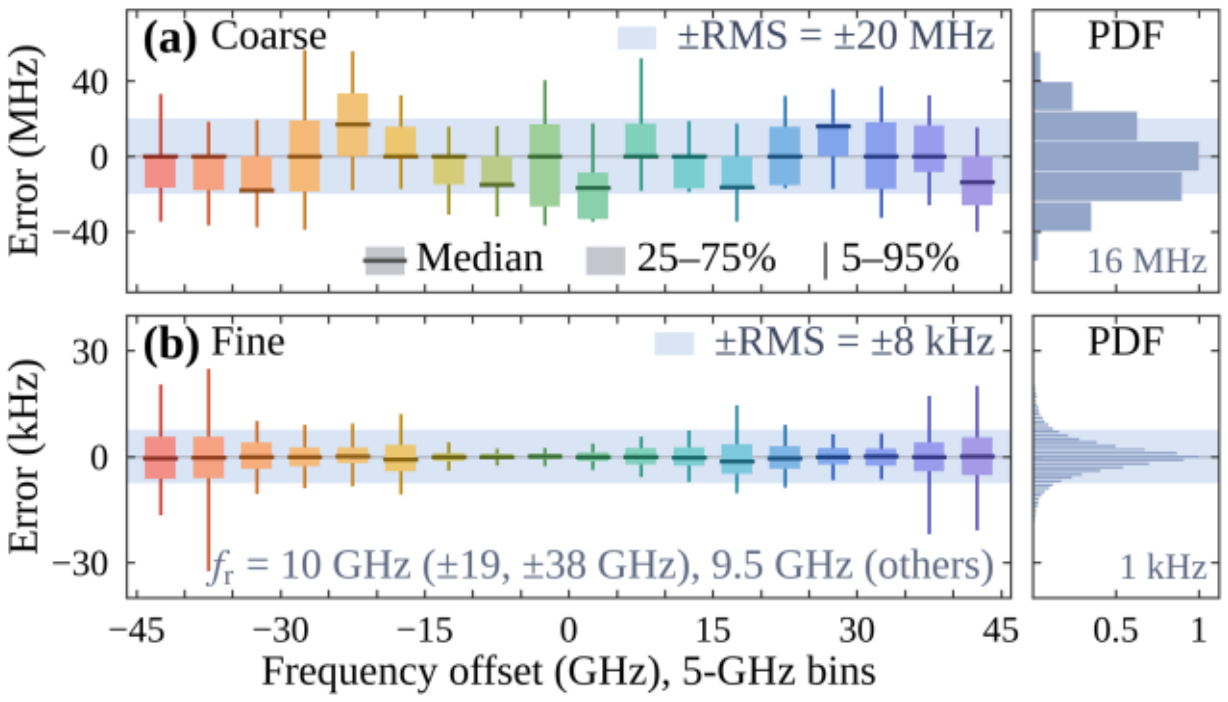

**Fig. 8.** Measurement error over the 90-GHz range. The SUT frequency is stepped from −45 to +45 GHz in 1-GHz steps and measured 200 times at each step, and each box collects the errors at five neighboring frequencies. (a) Box plot of the coarse errors, with their PDF on the right. (b) Box plot of the fine errors, with their PDF on the right. RMS, root mean square; PDF, probability density function.

### 3.7 Measurement speed and dynamic measurement

Figure 9 shows how fast and how accurately the system follows a frequency-hopping SUT. The SUT comes from the second AD9361 board, which jumps almost instantly between frequencies and dwells on each for 2 ms. It contains one, two or four tones in 1–5 GHz and hops in one of two orders, Hop A (1→2→3→4→5 GHz, $f_r = 9$ GHz) or Hop B (1→3→2→4→5 GHz, $f_r = 8.5$ GHz). One shot is taken every 1 ms. As shown in Fig. 9(a), the mean coarse error of each hop is within 21 MHz. To tolerate larger coarse errors during hopping, the fine step uses a default window centered at each computed IF and can also search two neighboring windows on each side. Adjacent windows overlap by 4 MHz, so together they cover up to about ±132 MHz around the computed IF. To keep each shot fast, each capture is shortened to $N = 1024$, which gives a 60-kHz resolution in the fine measurement instead of the 2 kHz in Figs. 6 and 8. A coarser resolution does not mean a larger error. The resolution sets how close two tones can be and still be told apart, whereas the error depends on how precisely the peak of each tone is located. As is common in frequency estimation based on the fast Fourier transform [36], the fine step fits a parabola through the strongest bin and its two neighbors and takes its vertex as the peak frequency, which locates the tone within a small fraction of a bin. The result is output in 1-kHz steps. The short capture thus speeds up each shot while keeping the error at the kHz level. Figure 9(b) comes from another run with two tones 10 MHz apart, whose coarse errors are similar to those in Fig. 9(a). It shows that the fine step also resolves other multi-tone SUTs. Figure 9(c) shows that, based on the coarse results in Fig. 9(a), the fine step resolves four tones only 2 MHz apart.

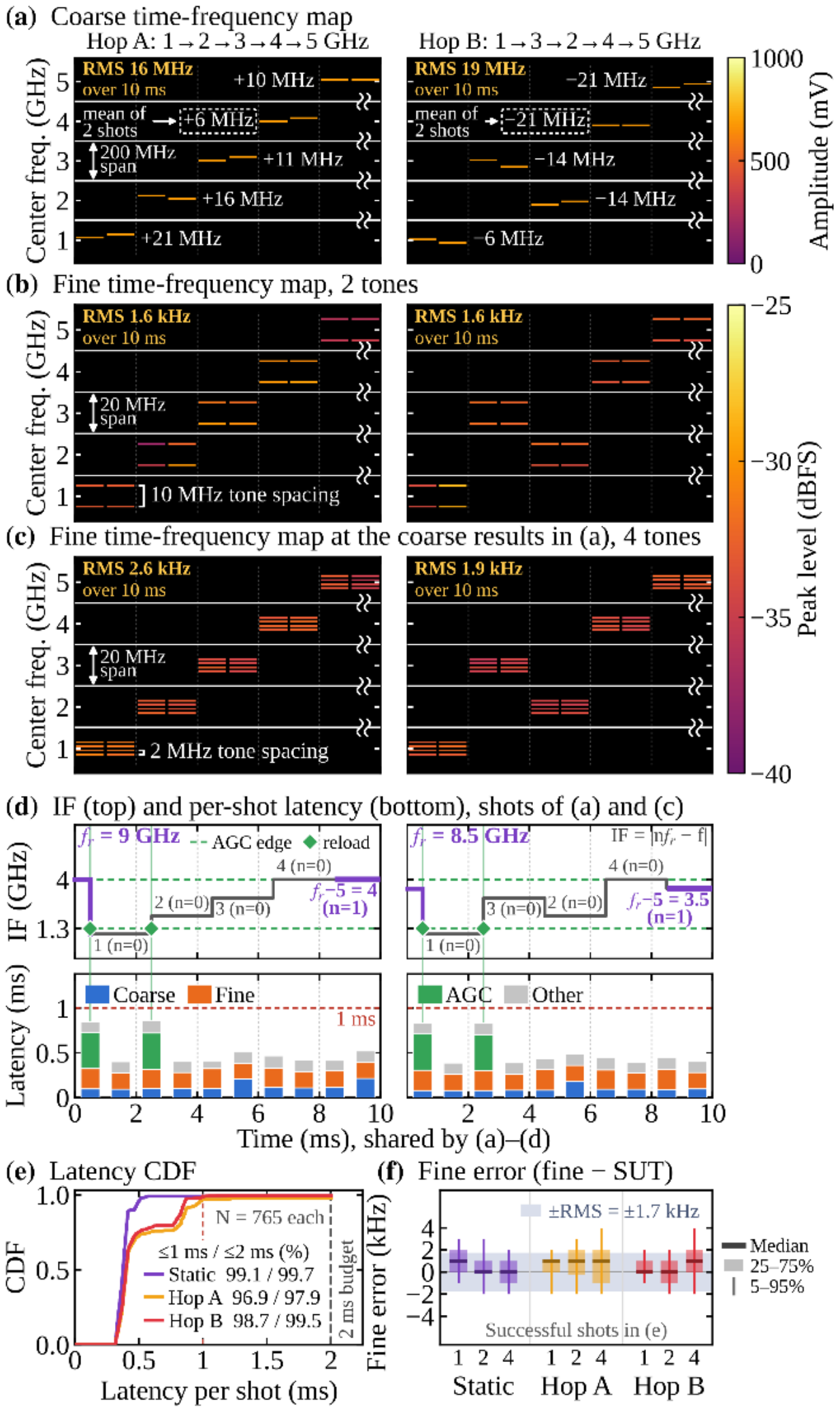

**Fig. 9.** Speed and accuracy of panorama-guided portrait measurement on frequency-hopping SUTs. (a) Coarse time–frequency map of a four-tone SUT hopping over 1–5 GHz in two sequences, Hop A at $f_r$ = 9 GHz (left) and Hop B at $f_r$ = 8.5 GHz (right), with two shots per hop. (b) Fine time–frequency map of a two-tone SUT. (c) Fine time–frequency map of the four-tone SUT, measured at the coarse results in (a), whereas the two-tone SUT in (b) is guided by another coarse run similar to (a). (d) IF (top) and latency of each shot (bottom) for the shots in (a) and (c). (e) CDF of the per-shot latency for static, Hop A and Hop B SUTs, each with 765 shots, 255 for each of one, two and four tones. (f) Fine error of the successful shots in (e), grouped by the number of tones. AGC, automatic gain control; CDF, cumulative distribution function.

Figure 9(d) shows the IF and the latency of each shot for the four-tone SUTs. The latency runs from the start of the coarse sampling to the output of all fine frequencies. A typical shot takes about 0.4 ms: about 0.1 ms for the coarse step, 0.2 ms for the fine step, and the rest for result checking, LO locking, input/output (I/O) and scheduling. The optical delay of about 1 μs, mainly in the 201.9-m HNLF, is negligible in comparison. A shot takes longer when the AD9361 reloads its gain table, which adds an automatic gain control (AGC) segment. The reload occurs when the AD9361 RX-LO crosses 1.3 or 4 GHz [37]. The RX-LO is set 8 MHz below the IF to keep the tone away from 0 Hz, where the zero-IF AD9361 has its DC offset and LO leakage. A 4-GHz IF therefore uses an RX-LO of 3.992 GHz, which does not cross 4 GHz, so only the hops into and out of the 1-GHz IF need a reload. In each 10-ms run, the two shots of the hops into and out of 1 GHz contain an AGC segment of about 0.4 ms, shown in green in Fig. 9(d), and each of them still finishes in about 0.85 ms.

Figure 9(e) shows that, of the 765 shots in each case (255 for each of the one-, two- and four-tone SUTs), 99.1% of those on static SUTs, whose tones do not change, and 96.9% and 98.7% of those in Hop A and Hop B succeed within 1 ms, and 99.7%, 97.9% and 99.5% succeed within 2 ms. The coarse and fine steps take a nearly fixed time, and one AGC reload adds about 0.4 ms, so a shot with one AGC reload still finishes within 1 ms. A shot exceeds 1 ms mainly when it contains a second AGC reload, possibly because the signal is too weak to reach the AGC threshold at the first attempt, so the AGC tries again. No shot exceeds 2 ms, because the fine step is skipped when it would run out of this budget. A shot fails when its coarse error is too large for the fine windows to catch the tones, when the coarse step detects no tone, or when it runs out of the 2-ms budget. If a shot cannot finish within 1 ms, the system lets it run for at most 2 ms and drops the next shot. The following shot starts on the next slot of the fixed 1-ms grid, so the delay does not accumulate. After each switch, a hopping emitter usually stays on the new frequency for a while, so even if one shot is dropped, the next shot still measures it. As shown in Fig. 9(f), the fine RMS error of the successful shots is 1.7 kHz, and it changes little whether the SUT is static or hopping and whether it has one, two or four tones.

To verify that the system can capture agile signals over a wide band, Figure 10 shows panorama-guided portrait measurement of a single tone hopping over 2–40 GHz, with $f_\mathrm{r}$ switched when needed. The tone comes from a frequency synthesizer (LFS11-0220-M), which cannot output two tones at the same time, and hops among six frequencies in two sequences, Hop A (2→10→18→22.5→34→40 GHz) and Hop B (2→22.5→10→40→18→34 GHz). Each frequency dwells for 5 ms after a switch of about 5 ms without output, shown in gray in Figs. 10(a) and 10(b), and one shot is taken every 1 ms. Figures 10(a) and 10(b) are the coarse and fine time–frequency maps of the two sequences. As shown in Fig. 10(a), the coarse RMS errors are 66 MHz in Hop A and 32 MHz in Hop B. It is worth noting that these RMS errors come from only the 30 shots with output in each sequence (six hops with five shots each), yet both exceed the 20-MHz RMS error in Fig. 8. Moreover, the mean coarse error of every hop in Hop A is positive, from +36 to +82 MHz, so the errors lean toward one direction. This comes from the drift of the SL and STL with temperature and other conditions. The drift in this run is larger than in most other runs, which makes it a good example for testing whether the system stays reliable under drift. Even so, as shown in Fig. 10(b), the fine RMS errors are only 3.1 and 5.0 kHz, and every tone is measured correctly. The 10-GHz hop in Hop A has the largest coarse errors, with an RMS of 84.7 MHz and a maximum of +119.0 MHz, both within the ±132-MHz search range, so no tone is lost. A wide search range alone, however, is not enough. When the drift reaches tens of MHz, the IF often falls outside the default window. Checking the neighboring windows one by one in every shot would then retune the AD9361 RX-LO again and again and slow down the measurement. To avoid this, the system uses the fine results to correct the coarse drift. For example, suppose the last three shots all find the same tone in the second window to the right of the default one. The system then treats this offset as drift and corrects the next coarse estimates by the same amount. The tone thus falls back into the default window and is found directly. The correction is updated when the offset changes again. As a result, although the raw coarse errors are large, each of the 60 shots needs only the default window, and the fine time stays at about 0.2 ms, as in Fig. 9. The guidance thus works in both directions: the coarse step tells the fine step where to look, and the fine step in turn corrects the coarse step. These results show that, even with a coarse drift of tens of MHz, the system tracks a hopping signal shot by shot over nearly 40 GHz with kHz-level accuracy.

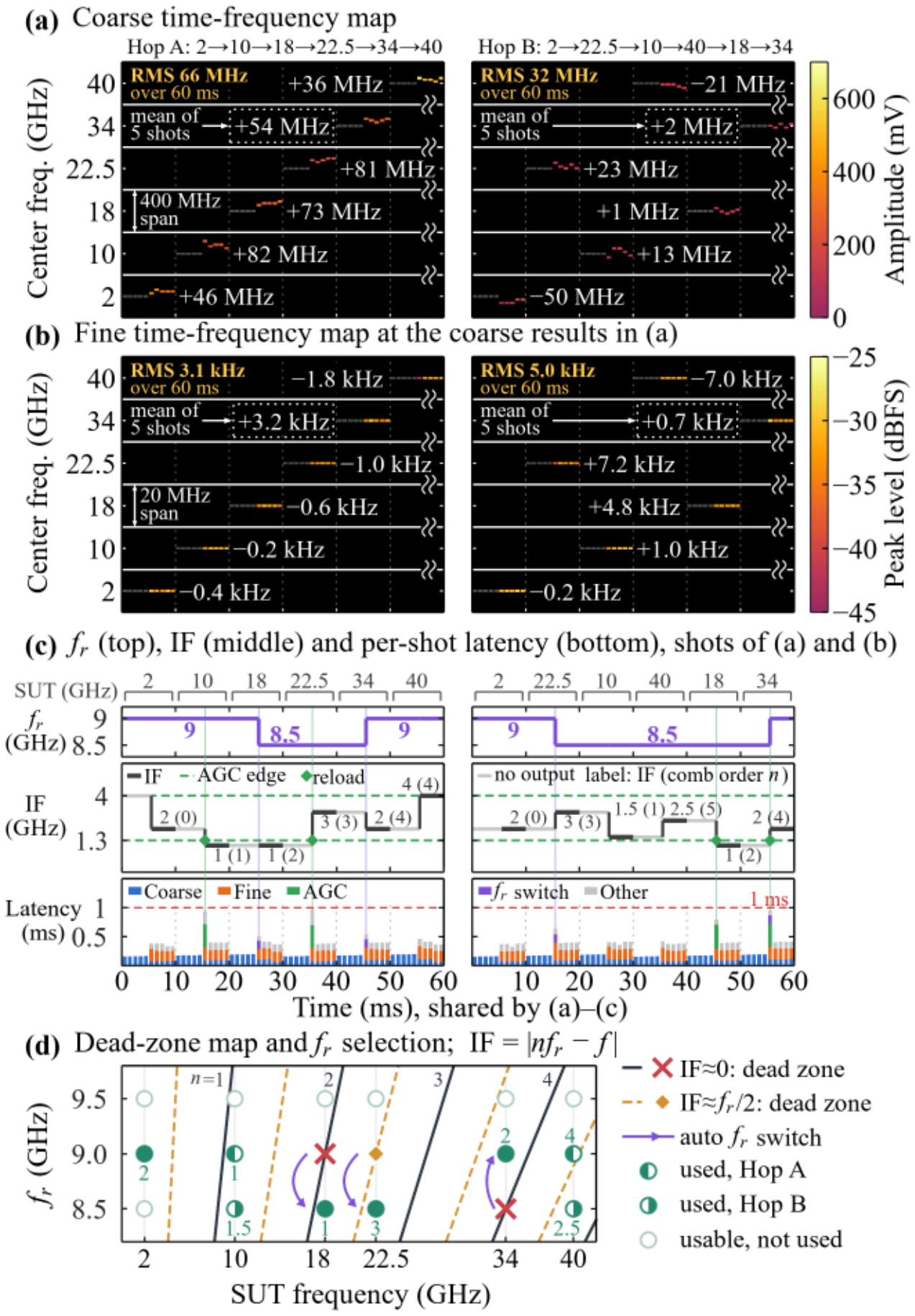

**Fig. 10.** Panorama-guided portrait measurement of a single-tone hopping over 2–40 GHz, with $f_r$ switched when needed. (a) Coarse time–frequency map of the SUT hopping in two sequences, Hop A (left) and Hop B (right), with five shots per hop. (b) Fine time–frequency map measured at the coarse results in (a). (c) $f_r$ (top), IF (middle) and latency of each shot (bottom) for the shots in (a) and (b). (d) Dead-zone map with the $f_r$ selected for each SUT frequency.

Because the LFS11-0220-M cannot output two tones at the same time, only one IF is present in each shot, so IF aliasing cannot occur, and the FPGA switches the comb spacing $f_r$ only when the next tone would fall into a dead zone. Figure 10(c) shows $f_r$ (top), the IF (middle) and the latency (bottom) of each shot, and Fig. 10(d) shows why $f_r$ is switched. At $f_r$ = 9 GHz, the 18-GHz tone would sit on the 2nd comb line and the 22.5-GHz tone midway between two lines, and at $f_r$ = 8.5 GHz, the 34-GHz tone would sit on the 4th line.

When the coarse step detects no tone, as during a switch, it repeats the sweep to search for a tone until a preset limit is reached, and the fine step is skipped. These shots therefore have a longer coarse segment and no fine segment, as shown in Fig. 10(c). As soon as a tone is detected, the fine step follows in the same shot. The first shot after a hop takes longer when it includes an AGC reload or an $f_r$ switch. Since the AD9361 RX-LO is set 8 MHz below the IF, it stays below 4 GHz even for the 4-GHz IF, so a reload occurs only when the IF crosses 1.3 GHz (green diamonds). The “Other” segment covers scheduling, result checking and LO locking, so it varies slightly from shot to shot. As shown in Fig. 10(c), it is about 0.1 ms longer at about 15 and 35 ms in Hop A. We attribute this mainly to LO locking, since an RF LO needs time to settle at a new frequency. The AD9361 RX-LO usually shortens this time by reloading a stored configuration. However, the storage is limited, and a configuration not in it must be set up again. In contrast, Figs. 9(d) and 12(c) show no such increase. They cover only a short part of a longer run, and the configurations they need had already been stored earlier in that run. Every shot in Fig. 10(c) still finishes within 1 ms, even the 34-GHz shot in Hop B, which includes both a reload and an $f_r$ switch.

## 3.8 Low-power detection and dynamic range

In real electromagnetic environments, signals from faraway or low-power emitters can be very weak. The coarse step must not miss them, because its result tells the fine step where to focus. Figure 11 shows the measurement of a weak tone alone and beside a strong one, with no RF amplifier in front of the modulators. A tone is detected when its coarse pulse or fine IF line exceeds a detection threshold, the level above which the coarse or fine step accepts a peak as a tone. The thresholds (dashed lines) are 7.5 codes of the 8-bit AD9481, about 3% of its full scale, for the coarse step and −45.9 dBFS for the fine step. As a 7-GHz tone drops from −5 to −18 dBm, its coarse pulse and fine IF line weaken but stay above these thresholds, as shown in Figs. 11(a) and 11(b), so both steps detect the tone down to at least −18 dBm. A low-noise amplifier (LNA) would lower this limit at the cost of earlier saturation.

Stronger tones saturate the coarse pulse but can still be located, like the +20-dBm tone at 5 GHz in Fig. 11(c). Even beside this tone, a 7-GHz tone 30 dB weaker still rises above the threshold, whereas a tone 35 dB weaker only reaches it, so the coarse step has a two-tone dynamic range of at least 30 dB.

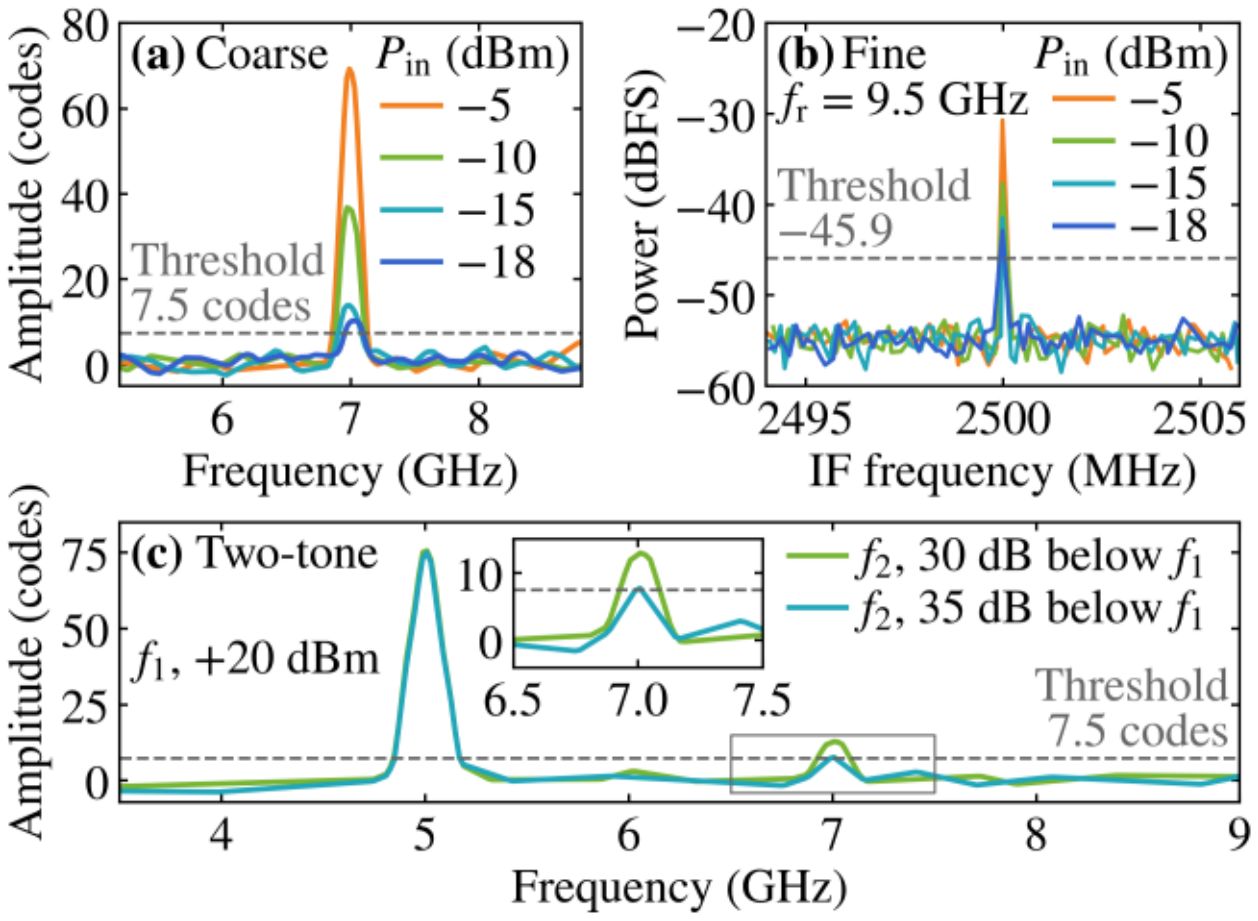

**Fig. 11.** Sensitivity test for a weak tone alone and beside a strong tone. (a) Coarse spectra of a single 7-GHz tone as its power drops from −5 to −18 dBm. (b) Corresponding fine IF spectra of (a). (c) Coarse spectra of a 7-GHz tone 30 or 35 dB weaker than a +20-dBm tone at 5 GHz. The dashed lines mark the detection thresholds.

## 3.9 Over-the-air measurement

All the above tests feed the SUT into the system through cables. Figure 12 shows the measurement over a real wireless link, including the setup, the sensitivity, and the tests under frequency hopping and link blockage. In the setup shown in Fig. 12(a), the frequency synthesizer (LFS11-0220-M, 2–40 GHz) drives a transmitting horn, and a receiving horn 1.45 m away picks up the 12–32 GHz signal. An LNA (AT Microwave AT-LNA-0243-4204P22, 2–43.5 GHz, 42-dB gain) amplifies the received signal and feeds it to the coarse and fine measurement links. A shot counts as a success when its fine IF is found in the AD9361 capture windows (each $W_L$ wide) set around the IF computed from the coarse estimate, and each success rate and RMS error in Fig. 12(b) is computed from 100 shots.

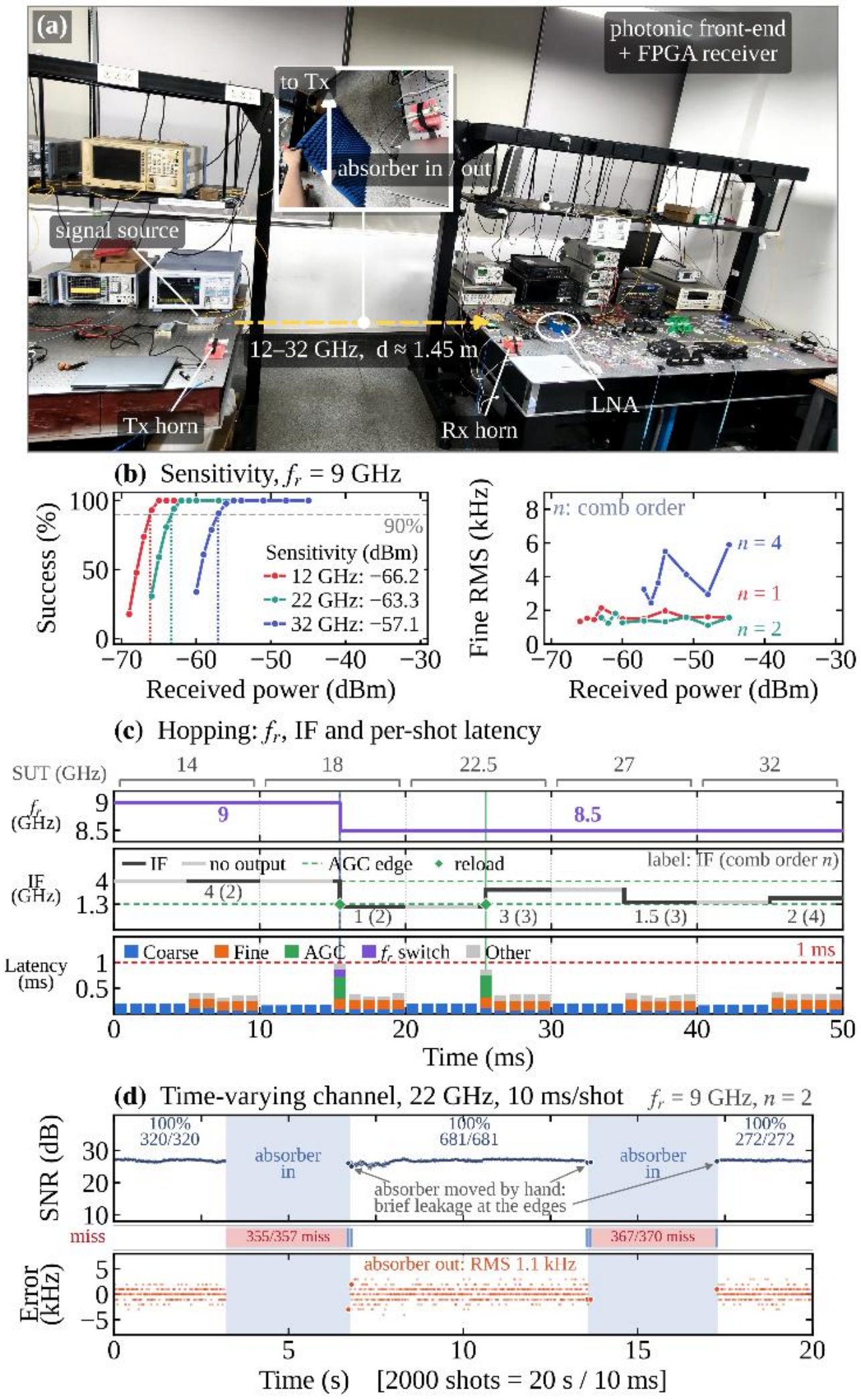

**Fig. 12.** Panorama-guided portrait measurement over a wireless link. (a) Experimental setup, with the Rx horn placed 1.45 m away from the Tx horn and followed by an LNA. An absorber (inset) can be moved in by hand to block the path. (b) Success rate (left) and fine RMS error (right) versus received power at 12, 22 and 32 GHz. (c) $f_r$ (top), IF (middle) and latency of each shot (bottom) when the SUT hops over 14–32 GHz. (d) SNR (top), missed shots (middle) and fine error (bottom) of a 22-GHz tone over 20 s, as the path is blocked and cleared twice. Rx, receiving; Tx, transmitting; LNA, low-noise amplifier; SNR, signal-to-noise ratio.

Figure 12(b) shows the success rate and the fine error versus the received power, with $f_r$ = 9 GHz. At 12, 22 and 32 GHz, which use the comb lines of orders $n$ = 1, 2 and 4, 90% of the shots still succeed at −66.2, −63.3 and −57.1 dBm, respectively. The sensitivity drops at higher frequencies because the free-space loss is larger and the components in the link have higher losses. The fine RMS error is about 1.5 kHz at 12 and 22 GHz but 2–6 kHz at 32 GHz, because the higher-order comb line used at 32 GHz multiplies the small jitter of the comb LO. Figure 12(c) shows the measurement of a single-tone hopping over 14–32 GHz (14→18→22.5→27→32 GHz) through the wireless link, with each frequency dwelling for 5 ms after a switch of about 5 ms without output, and one shot taken every 1 ms. For the 18-GHz SUT, the IF at $f_r$ = 9 GHz would be near zero, so the FPGA switches $f_r$ to 8.5 GHz, which moves the IF to 1 GHz. Every shot still finishes within 1 ms, including those with an AGC reload or the $f_r$ switch.

In practice, an obstacle may block the wireless path for a while, so the signal vanishes and then reappears. Figure 12(d) emulates this by moving an absorber into and out of the path by hand while a 22-GHz tone (source power 0 dBm) is measured every 10 ms. While the path is blocked, no tone is detected, except for a few shots at the edges while the absorber is being moved in or out. Once the path is cleared, every shot succeeds again, and the fine RMS error is 1.1 kHz. The SNR in Fig. 12(d) is the ratio of the fine spectral peak to the noise power in one 60-kHz bin.

# 4. Discussion

## 4.1 Comparison and advantages

Table 1 compares this work with representative two-step (coarse–fine) photonics-assisted MFM schemes. In schemes whose fine step relies on amplitude comparison or swept filtering, the fine error remains at the MHz or sub-MHz level [9,25,26,31,32]. Our previous FTTM–FTFM scheme lowers the fine error to the kHz level with a fixed comb spacing [33]. In all these schemes, however, the coarse step only selects an operating point or filters the fine results afterwards, the data are processed offline, and no hopping or wireless test is reported. Such schemes still have to trade range, accuracy and speed against each other. In this work, the coarse result sets up the fine step before each shot, determining $f_r$, the comb order, the sideband, and the capture windows. The fine step is no longer blind and passive, but actively configured. The ambiguities, dead zones, and IF aliasing are therefore avoided in advance, and a 56-MHz receiver can cover a 90-GHz range while the FPGA processes all data in real time. In turn, the fine result corrects the drift of the coarse step, so the measurement stays fast even when the lasers drift. To the best of our knowledge, this work represents the first demonstration in microwave photonic MFM that simultaneously achieves a 90-GHz measurement range, a kHz-level measurement error, and an acquisition time of approximately 0.4 ms per shot, while enabling hopping signal tracking across both cable and wireless transmission links. All this is realized on a compact hardware platform: no benchtop instruments such as an ESA or an OSC are required. Specifically, the STL acts simultaneously as the pump, the OFC seed, and the optical carrier; the synchronization signal replaces conventional reference pulses; the SL substitutes for wideband AWGs; and low-bandwidth PDs would suffice, as they only detect low-frequency pulses and intermediate frequencies. In short, turning the coarse step from a selector into a scheduler is what allows wide-range, high-accuracy, and real-time operation to be achieved together.

**Table 1. Comparison with representative two-step (coarse–fine) photonics-assisted MFM schemes**

| Ref. | Coarse → fine | Range | Fine error / resolution | Role of coarse result | Acquisition and processing | Hopping / wireless | Limitation |
| --- | --- | --- | --- | --- | --- | --- | --- |
| [9] | FTTM → FTPM (swept MRR → ML-calibrated ACF) | 1–40 GHz | 14.13 MHz RMS / 261.5 MHz[a] | Selects bias voltages | Offline, optical power meter | No / No | Needs ML calibration of 128 ACFs |
| [25] | FTTM → FTTM (fast wide sweep → slow narrow sweep) | 3–14 GHz | <20 MHz / — | Sets the center of the slow sweep | Simulation, AWG-generated sweeps | No / No | Simulation only, fine error at the tens-of-MHz level |

| Ref. | Coarse → fine | Range | Fine error / resolution | Role of coarse result | Acquisition and processing | Hopping / wireless | Limitation |
| --- | --- | --- | --- | --- | --- | --- | --- |
| [26] | FTTM → FTPM (LFM sweep → LO + Fano ACF) | 2–20 GHz | ±5.8 MHz (±0.59 MHz after NN compensation) / — | Selects LO frequency | Offline, OSC (≥0.52-GHz bandwidth) | No / No | Only single tones tested, needs a benchtop tunable LO |
| [31] | FTPM → FTPM (MDR array → large MDR) | 1.6–40 GHz | <60 MHz / — | Selects laser wavelength | Offline, optical power meter | No / No | Only single tones tested, ACF needs periodic recalibration |
| [32] | FTPM → FTPM (programmable MZI → MRR) | 0–20 GHz | 9 MHz RMS / — | Selects ACF interval | Offline, optical power meter | No / No | Error rises to 194.8 MHz RMS for three tones |
| [33] | FTTM → FTFM (SBS-based FTTM + OFC channelization → fixed OFC mixing) | 0–40 GHz | Mean <10 kHz / — | Filters fine results afterwards | Offline, OSC (≥1-GHz bandwidth) | No / No | Needs an extra frequency-shifted OFC to remove residual ambiguity |
| **This work** | **FTTM → FTFM (SBS swept laser → reconfigurable** OFC**)** | **90 GHz**[b] | **8 kHz RMS / 2 kHz** | **Plans the fine step beforehand: $f_r$, comb order, side and window positions** | **Real time on FPGA, 56-MHz receiver, ≈0.4 ms per shot**[c] | **Yes / Yes** | **Narrow 56-MHz window, so widely spread tones need several captures** |

MDR: micro-disk resonator; MZI: Mach–Zehnder interferometer; MRR: microring resonator; ACF: amplitude comparison function; ML: machine learning; LFM: linear frequency modulation; SBS: stimulated Brillouin scattering; OSC: oscilloscope; NN: neural network; —: not reported. [a] Error from the FTPM mode, resolution from the FTTM mode. [b] −45 to +45 GHz, verified equivalently with signals up to 45 GHz on both sidebands. [c] With N = 1024 (60-kHz resolution). In the hopping tests, at least 96% of the shots succeed within 1 ms.

## 4.2 Limitations

The present implementation still leaves room for improvement in three aspects. First, the 90-GHz range is verified only equivalently, with signals up to 45 GHz on the upper and lower sidebands. This range is limited mainly by the bandwidth of the optical and electrical components rather than by the SL, which also offers wider sweep modes at the cost of a poorer sweep quality. With components of higher bandwidth, such as thin-film lithium niobate modulators above 100 GHz [38], a direct measurement over 0–90 GHz would only require moving the SBS gain spectrum to the edge of the sweep band and about 19 usable comb lines instead of the present 15–17. Second, when the SUT contains many tones, the safe zones of $f_r$ shrink and may disappear, so some tones may be mismeasured or missed. This stems from the coarse error, which comes mainly from the frequency drift and jitter of the SL and STL. Using SL and STL with higher frequency stability, or locking SL and STL via some method, will reduce it, thereby narrowing the protection margin. Third, the measurement speed is limited by the present sampling and processing unit. A shot takes about 0.4 ms, mostly for spectral analysis, peak search and device configuration, and with a 56-MHz window, widely spread tones need several captures. A sampling and processing unit with more logic resources, a higher clock rate, a wider capture bandwidth and preloaded gain tables would shorten each shot.

# 5. Conclusion

In this work, we have proposed and experimentally validated a panorama-guided portrait measurement scheme for photonics-assisted MFM. It addresses two critical challenges of conventional two-step schemes. First, it is difficult to measure multi-tone signals with high accuracy over a wide band. Second, these schemes rely on offline processing and benchtop instruments, which prevents real-time measurement of fast-changing signals. The key idea is to let the coarse measurement guide the fine measurement before each shot. The SBS-based FTTM first gives a panorama of all tones, from which the FPGA chooses the comb spacing, works out the comb order and sideband of each tone, and captures only narrow windows around the computed IFs, so that the OFC-based FTFM can draw a portrait of each tone. Comb-order and sideband ambiguities, dead zones and IF aliasing are thus avoided before the measurement rather than corrected afterwards, and a receiver with a bandwidth of only 56 MHz covers the whole range. With this approach, the system achieves a fine RMS error of 8 kHz over a 90-GHz range and takes about 0.4 ms per shot, which allows it to track hopping multi-tone signals in real time, as also verified over a wireless link. Unlike previous two-step schemes, this work changes the role of the coarse measurement from a selector, which picks an operating point or filters the fine results afterwards, to a scheduler, which decides how the fine measurement is carried out before each shot. The fine measurement is thus no longer blind and passive, but actively configured. We believe that this scheme is promising for applications that need to identify frequency-agile signals over a wide band in real time, such as electronic warfare, cognitive radio, and spectrum management in future 6G networks, and paves the way toward compact, real-time photonic systems for sensing complex electromagnetic environments.

## Acknowledgment.

This work was supported in part by the National Natural Science Foundation of China under Grants 62371191 and 62401207, in part by the Shanghai Oriental Talent Program under Grant QNJY2024007, in part by the Fundamental Research Funds for the Central Universities, and in part by the Science and Technology Commission of Shanghai Municipality under Grant 22DZ2229004.